\documentclass[10pt]{ieeeconf}
\usepackage{graphicx}
\usepackage{booktabs}
\usepackage{tikz}
\title{Vibration-Based Recognition of Fingertip Contact Combinations on a Laptop Using a Single Exciter}
\addauthor{Nicholas Lu}{1}
\addauthor{Wooyoung Song}{1}
\addaffiliation{1}{University of Michigan, Ann Arbor, MI, USA}
\begin{document}
\maketitle
\begin{abstract}
We investigate whether a non-touch laptop can serve as a physical input surface using one finger-mounted vibration exciter and its built-in microphone. A fixed orthogonal frequency-division multiplexing (OFDM) probe and multilayer perceptron distinguish eight static fingertip contact configurations. In the original single-participant evaluation, using 470~ms of signal per trial (hold), the development-selected model achieves 88.1\% exact-set accuracy on 126 aligned test holds (with detected synchronization chirps) from 16 sessions; an exploratory model achieves 89.7\%. Transfer tests without retraining yield 47.9\% for a different wearer and 52.1\% for a shifted exciter position. These results suggest that the received response contains recognizable contact patterns, while limited training diversity motivates further evaluation across wearers and exciter positions.
\end{abstract}

\section{Introduction}
\label{sec:intro}
A non-touch laptop display provides visual output but cannot directly detect contact. Recognizing fingertip combinations could enable additional input commands without modifying the laptop. We investigate whether one wearable exciter and the built-in microphone can distinguish contact patterns and whether recognition transfers across wearers and exciter positions.

Active acoustic sensing uses controlled excitation to infer interactions: Touch \& Activate recognizes touch and grasp \cite{ono13}, FingerPing recognizes hand poses \cite{fingerping}, and FingerIO tracks finger motion \cite{fingerio}. Ripple and Ripple II demonstrate vibration communication, including OFDM reception using a microphone \cite{ripple15,ripple16}. Whereas Oh et al.\ infer contact by the uninstrumented index finger from touchscreen contact counts and report errors from indirect vibration propagation \cite[Fig.~12 and Sec.~7.2]{oh21}, we infer the contact states of two uninstrumented fingers at fixed locations from the response to one exciter transmitting an identical probe, without touchscreen measurements.

\section{Sensing Principle and Probe Design}
\label{sec:channel}
\begin{figure}[t]
\centering
\begin{tikzpicture}
  \node[anchor=south west,inner sep=0] (img) at (0,0)
    {\includegraphics[width=\columnwidth,height=40mm,keepaspectratio]{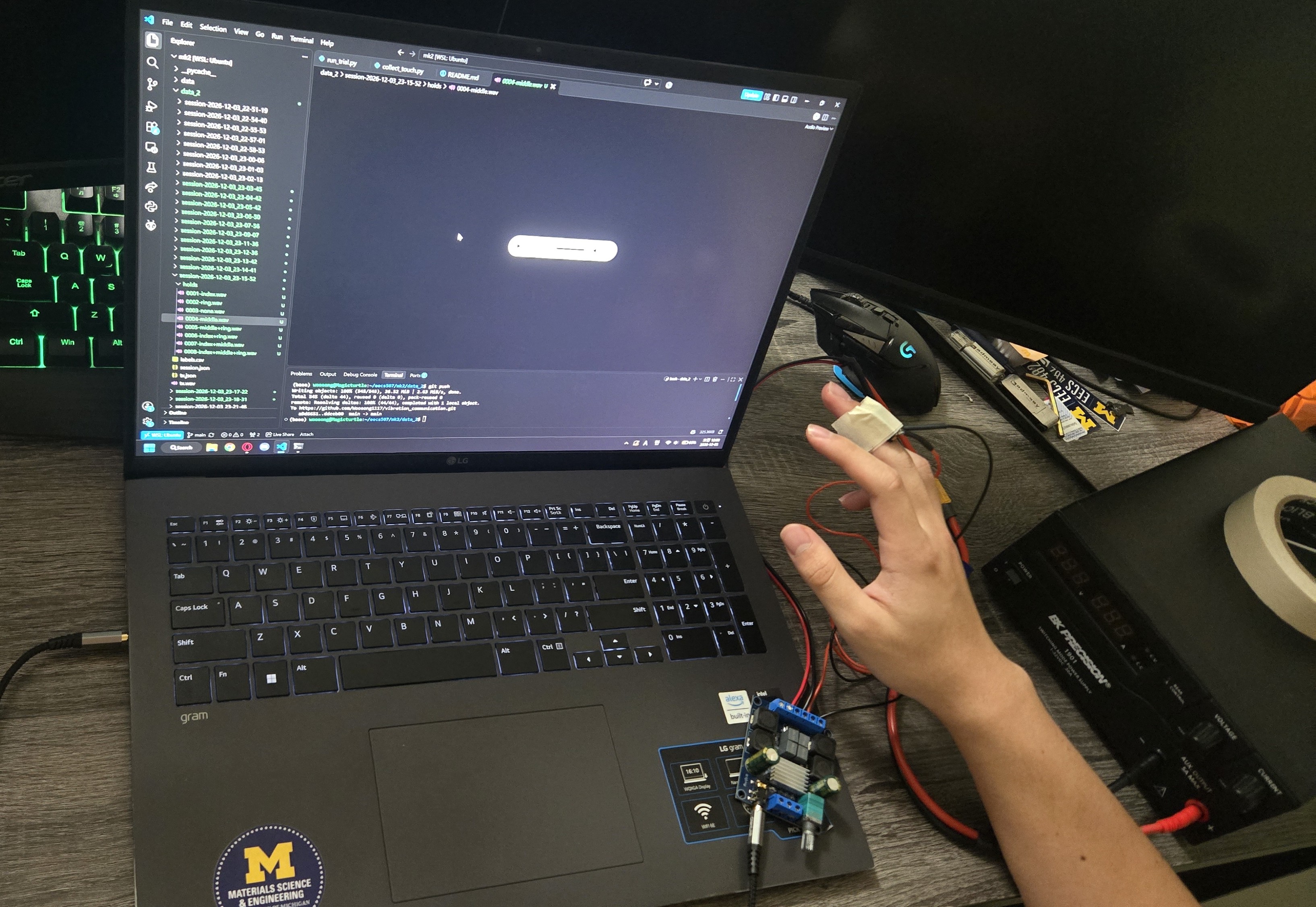}};
  \begin{scope}[x={(img.south east)},y={(img.north west)}]
    \node[fill=white,font=\scriptsize,inner sep=1pt] (e) at (0.12,0.55) {Exciter};
    \node[fill=white,font=\scriptsize,inner sep=1pt] (m) at (0.12,0.85) {Mic};
    \draw[red,thick,->] (e) -- (0.62,0.55);
    \draw[red,thick,->] (m) -- (0.45,0.95);
  \end{scope}
\end{tikzpicture}
\caption{Data collection setup with a finger-mounted exciter and the laptop microphone as receiver.}
\label{fig:setup}
\end{figure}

As shown in Fig.~\ref{fig:setup}, an audio amplifier drives a Dayton Audio BCE-1 exciter on the middle phalanx of the middle finger. An LG Gram's non-touch display serves as the contact surface. One channel of its uncovered microphone is recorded as 16-bit PCM at 48~kHz, with input level fixed at 40/100 throughout collection. Contact may change the received amplitude and phase; both mechanical and airborne paths may contribute.

To examine the effect of contact on reception, we conducted a preliminary 16-bps binary frequency-shift keying (BFSK) test under crowd noise. Decoding succeeded with direct contact but failed with an approximately 2-mm gap, suggesting that contact affects reception.

\begin{figure}[t]
\centering
\includegraphics[width=\columnwidth]{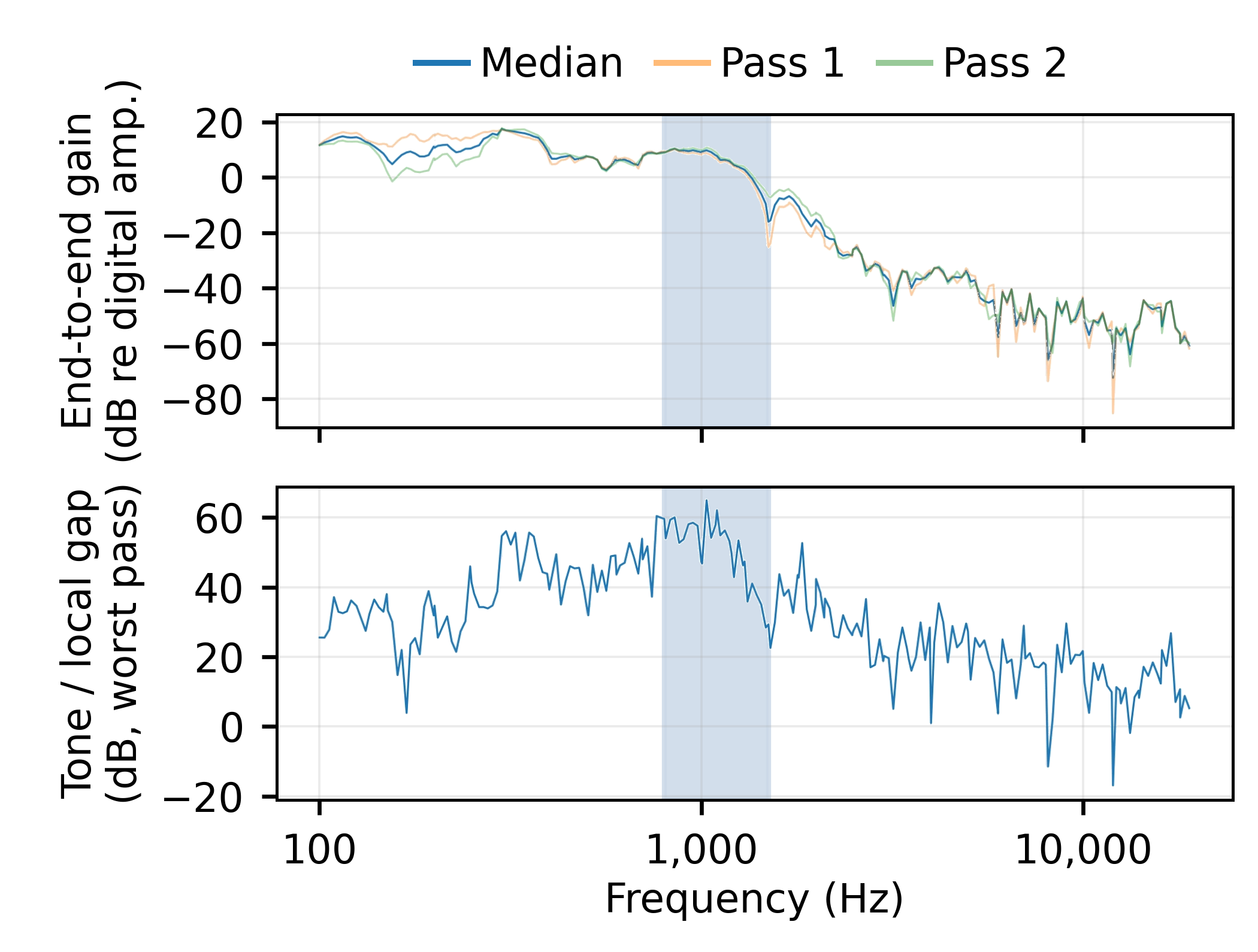}
\caption{Finger-mounted end-to-end frequency sweep; shaded region: 800--1,500~Hz probe band. Both acoustic and structural paths may contribute.}
\label{fig:sweep}
\end{figure}

We swept 223 frequencies from 100~Hz to 19~kHz in two passes. Fig.~\ref{fig:sweep} shows a finger-mounted measurement with display contact and no clipping. Received levels decline above approximately 1--2~kHz, with favorable tone-to-background separation around 1~kHz. We selected 800--1,500~Hz accordingly, consistent with prior use of frequencies above 500~Hz to reduce tactile sensation \cite[Sec.~4.2.3]{oh21}.

\section{Contact Recognition Method}
\label{sec:method}
\textbf{Data collection.} One participant provided the primary dataset in a quiet room. In each trial (a hold), the participant maintains a prompted contact configuration during playback of the fixed probe. Each session consists of one randomized round covering all eight subsets of the index, middle, and ring fingers, including no contact. Prompted fingers touch assigned screen marks while other fingers, palm, and wrist stay clear. The wearer lifts all fingers between trials. Software triggers playback and stores each hold with its prompted label.

\textbf{Channel estimation.} The fixed probe comprises a 100-ms synchronization chirp, a 20-ms gap, and seven 50-ms QPSK-OFDM symbols (one pilot and six payload symbols). An FFT of the final 40~ms of each symbol yields 29 active subcarriers spaced 25~Hz apart from 800 to 1,500~Hz. The complex response is estimated as $H_s[k]=Y_s[k]/X_s[k]$, where $X_s[k]$ and $Y_s[k]$ are known transmitted and received coefficients for symbol $s$ and subcarrier $k$.

\textbf{Features and classification.} Each symbol provides mean log-gain and 29 deviations from that mean. Running means and standard deviations of these values yield 30 average-gain and 30 gain-variation features. Averaged sine and cosine of phase differences between 28 adjacent subcarrier pairs yield 56 relative-phase features. The chirp contributes mean log-gain and 25 deviations over 850--1,450~Hz (26 features). The resulting 142 inputs are standardized using training statistics. A multilayer perceptron (MLP) with ReLU hidden units and eight outputs is trained on all seven prefixes of each hold using cross-entropy. One model predicts after each symbol from the chirp and symbols observed so far. Models are trained for 2,000 epochs.

\section{Evaluation and Discussion}
\label{sec:eval}
For the original setup, we recorded 520 holds across 65 sessions without retakes; each session was one eight-hold round. Four holds failed chirp alignment (two per split), leaving 390 of 392 development holds across 49 sessions and 126 of 128 test holds across 16 sessions. Overall, 516 holds (99.2\%) were retained. Five-fold development validation groups by session. Exact-set accuracy requires all fingertip states to match the prompted configuration (uniform chance: 12.5\%).
\begin{table}[t]
\centering
\caption{Exact-set accuracy (\%) for 32--16-unit MLPs on 126 aligned test holds. Time is measured from chirp onset.}
\label{tab:prefix}
\begin{tabular}{@{}rrrr@{}}
\toprule
Symbols & Time (ms) & Gain only & All features \\
\midrule
1 & 170 & 67.5 & 73.8 \\
3 & 270 & 73.0 & 82.5 \\
7 & 470 & 77.8 & 89.7 \\
\bottomrule
\end{tabular}
\end{table}

\textbf{Recognition performance.} Of 27 tested configurations, the full-feature MLP with 64 hidden units ranks highest in seven-symbol development validation (73.3\%, 286/390) and reaches 88.1\% (111/126) on test. A 32--16-unit MLP obtains 70.3\% in validation and 89.7\% (113/126) on test. Higher test scores may reflect more training holds (390 versus about 312 per validation fold) or easier sessions. As test scores were inspected across configurations, the latter result is exploratory. Table~\ref{tab:prefix} shows improvement with observation duration and an 11.9-point advantage over the same-size gain-only baseline at seven symbols. Durations exclude processing latency. Counting alignment failures as errors yields 86.7\% (111/128) and 88.3\% (113/128), respectively.

\textbf{Individual contacts.} At seven symbols, the exploratory model correctly classifies middle-finger contact state on all 126 holds (100.0\%) and index and ring contact on 118 each (93.7\%). Ten of 13 exact-set errors involve one incorrect finger state. Contact by the exciter-bearing middle finger provides a direct mechanical path to the display, which likely makes its state easier to distinguish; recognition of the uninstrumented index and ring fingers is the more informative test of the approach.

\textbf{Transfer across wearers and exciter positions.} Without retraining, we tested a different wearer with the exciter on the middle phalanx and the original wearer with the exciter moved to the proximal phalanx of the middle finger. Each condition comprised six eight-hold sessions with the same contact configurations and screen marks. The transfer sessions used the same laptop placement and microphone settings. Exact-set accuracy was 47.9\% (23/48) and 52.1\% (25/48), respectively. Both exceed the 12.5\% uniform-guessing baseline but are 41.8 and 37.6 percentage points below the original-condition result of 89.7\%, indicating limited transfer beyond the training conditions. The two drops are similar, so these data cannot separate wearer effects from placement effects.

\section{Limitations and Conclusion}
\label{sec:conclusion}
The results suggest that received signal patterns distinguish static contact combinations in the recorded geometry, even for uninstrumented fingers. However, the primary evaluation used one wearer, one exciter position, and one laptop. The transfer tests use the original test split as a baseline rather than a verified contemporaneous same-wearer, same-position control; consequently, drift between collection periods cannot be excluded. Session-grouped validation separates sessions, but the elapsed time across the original 65 sessions is unconfirmed, so generalization across time-separated collection periods is not established.

The lack of training diversity may contribute to limited transfer. Collecting data across wearers and exciter positions could help the model learn contact-related patterns that are less sensitive to these changes. This hypothesis requires evaluation on unseen wearers and positions. Fixed marks confound finger identity with location, and contact force may affect the response \cite{force15}. Remounting can also affect wearable pose recognition \cite{thumbtrak}. Internal microphone processing and acoustic versus structural contributions were not characterized. The probe is audible, and its perceptibility was not assessed. Future work should also vary contact locations and evaluate dynamic gestures and environmental noise.

\bibliographystyle{IEEEtran}
\bibliography{refs}
\end{document}